\documentclass[aps,prl,twocolumn,superscriptaddress,floatfix,longbibliography]{revtex4-2}
\usepackage{graphicx}
\usepackage{amsmath,amssymb}
\usepackage{bm}
\usepackage[colorlinks=true,linkcolor=blue,citecolor=blue,urlcolor=blue]{hyperref}

\newcommand{\gt}{\tilde\gamma}
\newcommand{\EN}{\mathcal{E}_N}
\newcommand{\xiN}{\xi_N}
\newcommand{\nuc}{\nu_{\rm core}}
\newcommand{\tam}{t_{\rm am}}

\begin{document}

\title{Altermagnetically ordered vortex cores in superconductors}

\author{Madhuparna Karmakar}
\email{madhuparna.k@gmail.com}
\affiliation{Department of Physics and Nanotechnology, SRM Institute of Science and Technology, 
Kattankulathur, Chennai 603203, India}

\date{\today}

\begin{abstract}
We show that a dynamical (self-consistently determined), Ising-like N\'eel field nucleates in the vortex cores of an altermagnetic superconductor, where the superconducting order parameter is suppressed and the competing altermagnetic order can survive. Using a periodic Ginzburg--Landau vortex-lattice solver with a free N\'eel field $\nu(\mathbf r)$, we map out the U/C/S/N phase diagram (uniform order, core-localised order, suppressed order, normal state). The ordering sets in continuously, with $\nuc^2$ linear in the distance to the critical coherence length $\xi_c$ and in the field $b$ (mean-field exponent $1/2$, no hysteresis). The altermagnetic gradient coupling $\epsilon_t$ enlarges the ordered region and makes the N\'eel core elliptical. Because the sign of the N\'eel order follows the field, the orientation of this ellipse is unchanged under field reversal, unlike the rotation found when the altermagnetic order is held fixed. A real-space Bogoliubov--de Gennes (BdG) calculation on a lattice reproduces the $\cos2\varphi$ vortex magnetisation texture, with an amplitude consistent with linear scaling in the altermagnetic splitting, and shows that the energetically preferred orientation of a vortex pair changes from diagonal to aligned with the altermagnetic axis as $\tam$ and the Zeeman field grow.
\end{abstract}

\maketitle

\textit{Introduction:}
Altermagnets are collinear compensated magnets whose spin splitting has $d$-, $g$- or $i$-wave symmetry in momentum space while the net magnetisation vanishes~\cite{Smejkal1,Smejkal2,Roig}. Their combination with superconductivity has produced a rapidly growing set of predictions, including $0$--$\pi$ and $\varphi$ Josephson junctions~\cite{Ouassou,LuPhi}, finite-momentum pairing~\cite{ZhangHu,Chakraborty}, superconducting diode effects~\cite{Banerjee,SimKnolle} and new pairing channels~\cite{Mazin,Ma}, together with quasiclassical transport theories for unconventional magnets~\cite{Kokkeler}.

Existing theories of vortices in altermagnetic superconductors treat the altermagnetic order as a fixed background. Mazanik and Bergeret~\cite{MB} add a term $B_a N_a K_{jk} D_j\Psi D_k^*\Psi^*$ to the Ginzburg--Landau (GL) functional with a fixed N\'eel vector $\mathbf N$. They find elliptical vortices whose orientation flips under $H\to-H$, and a nonreciprocal vortex--vortex interaction. de las Heras \emph{et al.}~\cite{Heras} derive the same structure from the Usadel equation in the diffusive limit, with a term $\propto h_a K_{ajk}\Pi_j\Delta\,\Pi_k^*\Delta^*$. They find a magnetisation $M\propto K_{ajk}\Pi_j\Delta\,\Pi_k^*\Delta^*$ that is nonzero at zero field and has a $\cos2\varphi$ form around a vortex. In both works the altermagnetic exchange field is an input. Related GL work on thin films also keeps $\mathbf N$ fixed~\cite{Probe}, so that the altermagnetic order enters these vortex problems only as a fixed anisotropy.

The altermagnetic order is itself a thermodynamic order parameter that competes with superconductivity, so it should respond to the suppression of the condensate in a vortex core. Competing order that survives where $|\Delta|\to0$ is familiar from other systems. Antiferromagnetic vortex cores were predicted in the SO(5) picture of the cuprates~\cite{SO5}, field-induced spin-density-wave order near the cores was analysed in mean-field and Landau theories~\cite{ZhuTing,Demler}, and magnetic order associated with the vortex cores was observed by neutron scattering and NMR~\cite{Lake,Mounce}. Similar core-localised spin-density-wave order was found for multiband iron-based superconductors~\cite{Mishra}, and vortex-induced spin order also appears in Ising superconductors~\cite{Ising}. The closest GL analogue to the present work is a superconductor coupled to an Ising nematic order parameter, where a biquadratic coupling and a trilinear derivative coupling make the vortex cores elliptical and control the vortex interactions~\cite{Severino1,Severino2}. To our knowledge, no study treats a dynamical altermagnetic order parameter that nucleates in vortex cores. 

Here we add a free Ising-like N\'eel field $\nu(\mathbf r)$ with its own stiffness, coupled to the condensate through $\nu^2|\Psi|^2$ and through the altermagnetic gradient term. We solve the periodic vortex lattice from the dilute limit up to $H_{c2}$ and obtain the phase diagram of uniform, core-localised and suppressed N\'eel order.

Our main result is that the vortex cores order first: (i) the N\'eel field nucleates in the cores, where the condensate is suppressed, while it remains absent between vortices, and the onset is continuous, with mean-field scaling in both the N\'eel coherence length $\xiN$ and the magnetic field $b$. (ii) The altermagnetic gradient coupling $\epsilon_t$ enlarges the ordered region and makes the ordered core elliptical. Because the sign of the dynamical N\'eel field follows the field, the ellipse keeps its orientation when the field is reversed, whereas for a fixed altermagnetic order it rotates~\cite{MB}; the response of the vortex cores to field reversal therefore distinguishes altermagnetic order induced in the cores from intrinsic order. At small $\xiN$ the order is suppressed in an intermediate window of fields, which defines the S pocket. (iii) A real-space BdG calculation with fixed altermagnetic splitting reproduces the $\cos2\varphi$ vortex magnetisation and shows that the preferred orientation of a vortex pair changes with $\tam$ and the Zeeman field.

\textit{Model and methods:}
The GL free-energy density, averaged over the periodic vortex-lattice cell, is
\begin{multline}
f=\Big\langle -\omega+\tfrac12\omega^2+g_x\,\mathrm{kin}_x+g_y\,\mathrm{kin}_y+\gt\,\nu^2\omega\\
+\EN\big(-\nu^2+\tfrac12\nu^4\big)+\EN\,\xiN^2|\nabla\nu|^2+B_{\rm red}^2\Big\rangle,
\label{eq:f}
\end{multline}
with $g_{x,y}=1\pm\epsilon\,\nu\,B_{\rm red}$. Here $\omega=|\Psi|^2$ is the condensate density, $\nu$ the N\'eel field, $\mathrm{kin}_{x,y}$ the gauge-covariant gradient energies, and $B_{\rm red}=\kappa B/B_{c2}$ the local induction in reduced units. $\epsilon=\epsilon_t/\kappa$ carries the altermagnetic gradient ($K$) coupling with $\kappa=1.5$ (where $\kappa$ is the GL parameter), and we take $\epsilon_t\in\{0,0.3\}$ for the phase map and $\epsilon_t=0.6$ to display the core anisotropy. The parameter $\gt$ sets the strength of the $\nu^2\omega$ coupling through which the N\'eel field and the condensate compete, $\EN$ is the depth of the $\nu$ potential, $\xiN$ its coherence length and $b=\langle B\rangle/B_{c2}$ the mean induction. Since $\epsilon=\epsilon_t/\kappa$, the coupling is $\epsilon\,\nu B_{\rm red}=\epsilon_t\,\nu B/B_{c2}$.

\textit{Numerical scheme:}
We solve the GL equations with the Fourier relaxation method for periodic vortex lattices \cite{Brandt,Brandt2003}, which we extend to a dynamical N\'eel field. All fields are expanded on the reciprocal lattice of the vortex cell, so one calculation covers the full range of induction from the dilute lattice to $H_{c2}$; here $b=0.1$ to $0.65$. The update equations, the modifications needed at large $\epsilon_t$ and $b$, and the accuracy checks are derived in the Supplemental Material~\cite{SM}.

Every parameter point is solved from two initial conditions, $\bar\nu_0=0.05$ and $0.9$. Both converge to the same state, with $\nuc$ agreeing to better than $10^{-10}$, so there is no hysteresis. We classify the solutions as U (uniform order, $\bar\nu>0.2$), C (core-localised order, $\nuc>0.3$), S (suppressed order, all other cases including $\nu=0$) and N (normal state).

\textit{Microscopic check:} We solve the real-space BdG equations on an $L=24$ torus with $s$-wave attraction $U=2$, $\mu=0$, $t'=0.2$ and $T=10^{-4}$. The altermagnetic hopping is $t_x(\sigma)=t+\sigma\tam/4$ with $t_y$ opposite, and a Zeeman term $-\sigma h$ acts on every site. Two vortices sit in the cell (Peierls phases with $\alpha=1$). The free energy is the grand potential
\begin{multline}
F=\sum_E\big[\min(E,0)-T\ln(1+e^{-|E|/T})\big]\\
+\sum_i\frac{|\Delta_i|^2}{U}+n(h-\mu).
\end{multline}
$F$ is stationary at the self-consistent $\Delta$, which we have verified numerically. Self-consistency is iterated until $\max_i|\delta\Delta_i|<10^{-7}$. To compare arrangements of the vortex pair, we initialise $\Delta$ with the phase winding of two vortices whose cores are separated by $(12,0)$ (aligned with the $y$ axis, I), $(0,12)$ (aligned with the $x$ axis, J) or $(12,12)$ (diagonal, D), and take the self-consistent state reached from each initial condition.

\begin{figure*}[t]
\includegraphics[width=\textwidth]{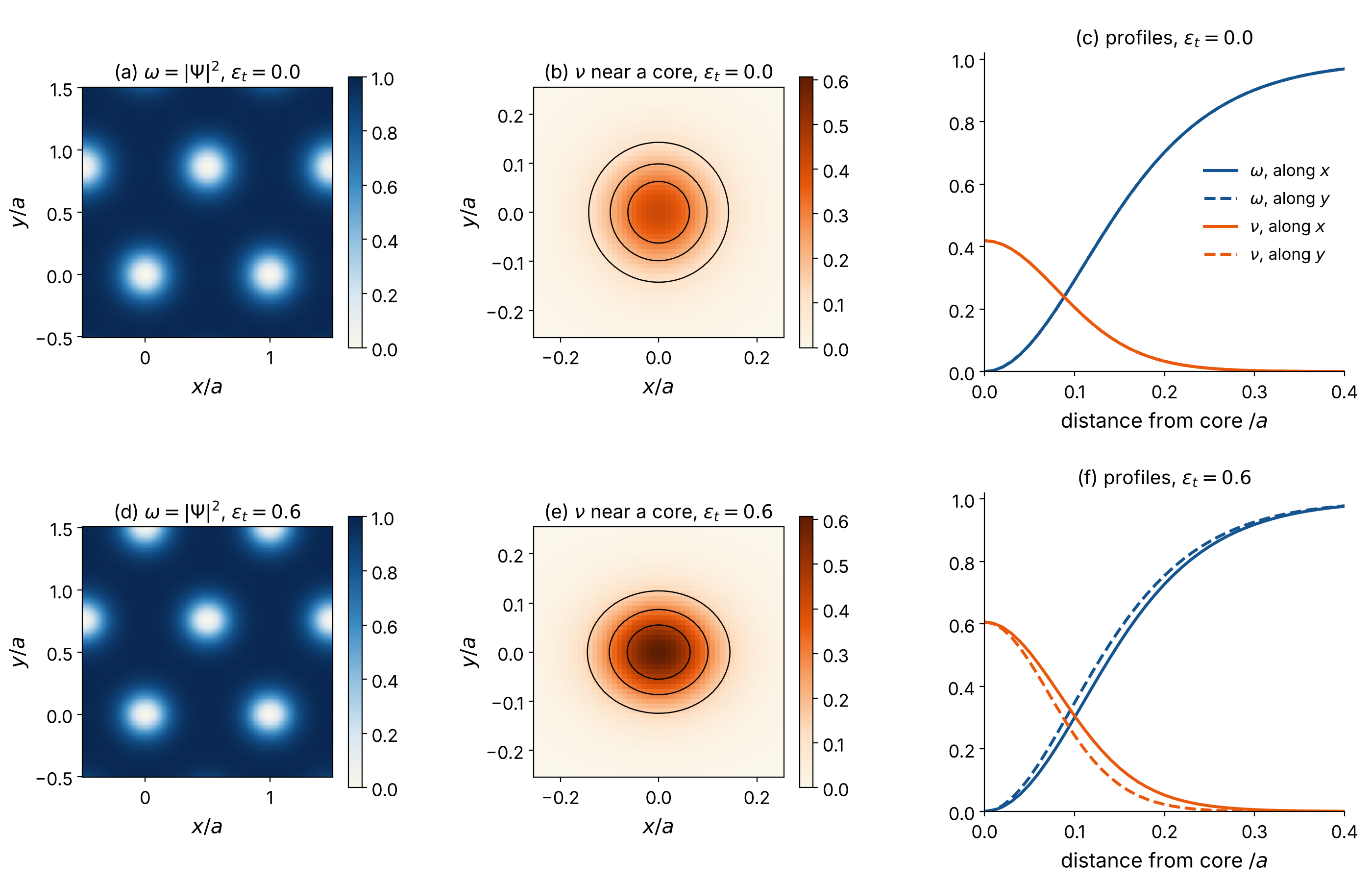}
\caption{N\'eel order localised in the vortex cores (C phase) at $\xiN=0.3$, $\gt=0.4$, $\EN=0.15$ and $b=0.1$, without ($\epsilon_t=0$, top row) and with ($\epsilon_t=0.6$, bottom row) the altermagnetic gradient coupling. (a,d) Condensate density $\omega$ over the vortex lattice. (b,e) N\'eel field $\nu$ around one core; the lines are contours at $1/4$, $1/2$ and $3/4$ of its core value. (c,f) $\omega$ and $\nu$ against distance from the core along $x$ (solid) and $y$ (dashed). Lengths are in units of the vortex spacing $a$ along $x$.}
\label{fig:core}
\end{figure*}

\textit{Continuous nucleation of N\'eel order in the core:}
Figure~\ref{fig:core} shows a representative state with core-localised order in a dilute lattice ($b=0.1$). Without the gradient coupling (top row, $\epsilon_t=0.0$ ) the N\'eel field is confined to the vortex cores, where the condensate is suppressed: $\nu$ reaches $0.42$ at the core, where $\omega=0$, and falls below $10^{-5}$ between vortices, so its cell average is only $\bar\nu=0.023$. The half width of the $\nu$ peak ($0.09a$, with $a$ the vortex spacing) is smaller than that of the condensate hole ($\omega<1/2$ within $0.14a$ of the core), so the N\'eel order sits inside the core rather than filling it.

The gradient coupling makes this core order anisotropic (bottom row, $\epsilon_t=0.6$). Through $g_{x,y}=1\pm\epsilon\nu B_{\rm red}$, the ordered core lowers the gradient cost along $x$ and raises it along $y$. The N\'eel core is then elongated along $x$ (half widths $0.11a$ along $x$ and $0.09a$ along $y$), the phase winding of the vortex becomes elliptical with $\alpha_x/\alpha_y=g_y/g_x=0.76$ at the core, and the vortex lattice is compressed along $y$ to an aspect ratio of $0.87$ relative to the triangular lattice. This is the altermagnetic counterpart of the elliptical cores produced by the trilinear nematic coupling~\cite{Severino1}, with the difference that here the coupling contains the field $B$, which ties the anisotropy to the field and to the sign of $\nu$. The anisotropy also feeds back on the amplitude, raising $\nuc$ from $0.42$ to $0.61$. The distortion grows with $\epsilon_t$: at the value $\epsilon_t=0.3$ used in the phase map below, $g_y/g_x=0.90$ at the core, and at $\epsilon_t=0.5$ it is $0.82$. For $\epsilon_t\ge1$ the core anisotropy runs away ($g_y\to0$) and no solution exists within the linear coupling, so we use $\epsilon_t=0.6$ to display the effect (the full dependence on $\epsilon_t$ and the core at $\epsilon_t=0.3$ are shown in Figs.~S2 and S3 of Ref.~\cite{SM}). Because the sign of the selected $\nu$ follows the field (see the section on the gradient coupling), the product $\nu B$ and hence the orientation of the ellipse are unchanged when the field is reversed. This differs from a fixed N\'eel vector, for which the vortex ellipse rotates under field reversal~\cite{MB}.

The N\'eel field turns on continuously, with the mean-field exponent. At $\gt=0.4$, $\EN=0.15$, $\nuc^2$ is linear in $\xiN$, and a fit of $\nuc$ to $(\xi_c-\xiN)^\beta$ gives $\beta=0.498$ to $0.502$ in all six cases (Table~S1 of Ref.~\cite{SM}). The critical coherence length depends only weakly on $b$, and the absence of hysteresis noted above rules out a first-order jump in the explored range.

\begin{figure*}[t]
\includegraphics[width=0.85\textwidth]{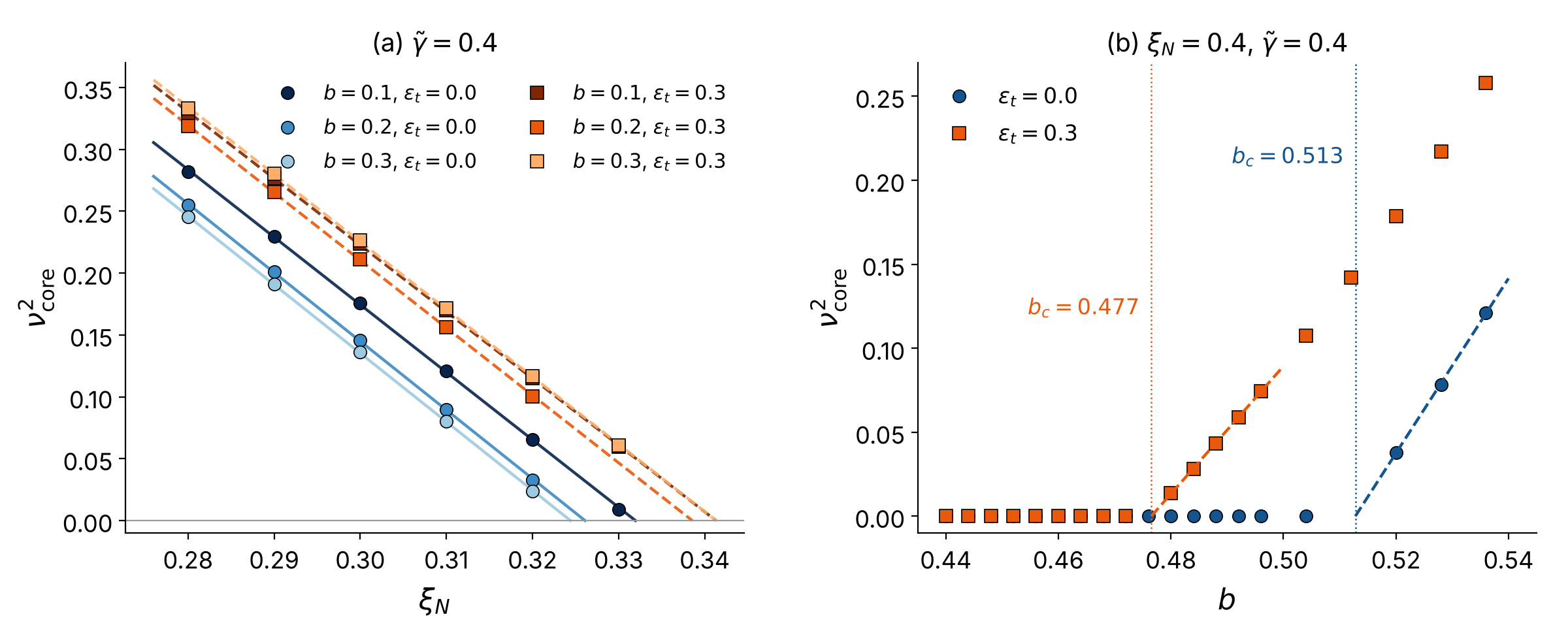}
\caption{(a) $\nuc^2$ against $\xiN$ at $\gt=0.4$, $\EN=0.15$ for $b=0.1$, $0.2$ and $0.3$, with $\epsilon_t=0$ (circles, solid lines) and $\epsilon_t=0.3$ (squares, dashed lines). The lines are linear fits, which cross zero at $\xi_c$. (b) $\nuc^2$ against $b$ at $\xiN=0.4$, $\gt=0.4$. The dashed lines are linear fits just above the onset and the dotted lines mark the onset fields $b_c$.}
\label{fig:onset}
\end{figure*}

At $\gt=0.5$, $\xi_c$ falls below $0.29$ for $\epsilon_t=0$ and is about $0.30$ to $0.32$ for $\epsilon_t=0.3$. The same law holds as a function of field. At $\xiN=0.4$, $\gt=0.4$ and $\EN=0.15$, $\nuc^2$ is linear in $b$ above the onset field $b_c=0.513$ for $\epsilon_t=0$ ($\nuc=0.195$, $0.280$, $0.348$ at $b=0.520$, $0.528$, $0.536$). For $\epsilon_t=0.3$ the same fit gives $b_c=0.477$ ($\nuc=0.117$, $0.168$, $0.208$, $0.242$ and $0.273$ at $b=0.480$, $0.484$, $0.488$, $0.492$ and $0.496$). Figure~\ref{fig:onset} shows both laws. The onset field depends on $\gt$ and $\EN$ only through $\gt/\EN$ for $\epsilon_t=0$, as we verify in Ref.~\cite{SM}.

\begin{figure}[t]
\includegraphics[width=\columnwidth]{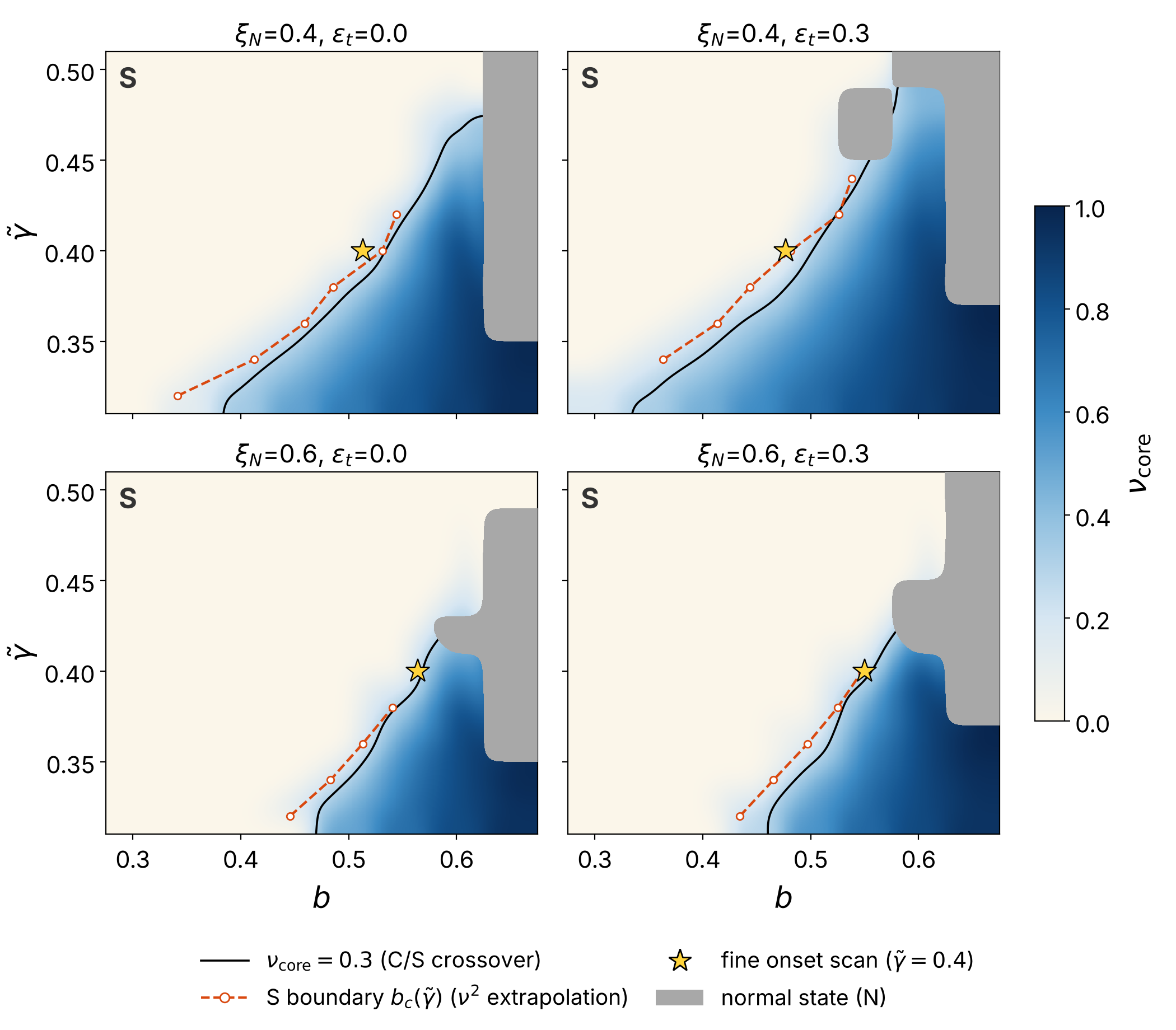}
\caption{Phase map in $(b,\gt)$ at $\EN=0.15$ for $\xiN=0.4$ and $0.6$ and $\epsilon_t=0$ and $0.3$. Colour shows $\nu_{\rm core}$, interpolated and lightly smoothed between scan points (spacing $0.05$ in $b$ and $0.02$ in $\gt$). Grey regions are the normal state. Ten scan points (of $380$), mostly at the onset, reached the iteration limit before full convergence; their colour is interpolated from neighbouring points. The black line is $\nu_{\rm core}=0.3$, the dashed line the onset field $b_c(\gt)$, and the star the onset from the finer scan at $\gt=0.4$.}
\label{fig:map}
\end{figure}

\textit{Phase diagram and the S pocket:}
The onset field $b_c$ rises with $\gt$, so a stronger coupling of $\nu^2$ to the condensate pushes the N\'eel order to higher fields. At $\xiN=0.4$, $b_c$ goes from about $0.34$ at $\gt=0.32$ to $0.53$ at $\gt=0.40$ for $\epsilon_t=0$, a slope of about $2$ per unit $\gt$. Above $b_c$, $\nuc$ grows smoothly through the labels S, C and U, so the C/U boundaries are crossovers and only the S boundary is sharp. Figure~\ref{fig:map} shows the full map. The lines in it are drawn as follows. The onset field $b_c(\gt)$ is obtained at each $\gt$ by a linear fit of $\nuc^2$ against $b$ through the first two ordered points ($\nuc>10^{-3}$) of the scan with spacing $0.05$ in $b$, extrapolated to $\nuc^2=0$; this uses the mean-field law established above. We show it only where at least two ordered points lie below the normal state ($\gt\le0.44$). Its error is about $0.02$, as the comparison with the finer onset scan at $\gt=0.4$ ($b_c=0.513$ against $0.531$ for $\epsilon_t=0$) shows. The line $\nuc=0.3$ is the contour of the interpolated $\nuc$ field and marks the C/S crossover; it is a guide to the eye, not a phase boundary. The normal-state region contains the scan points at which $\bar\omega$ vanishes.

\emph{Non-monotonic $\nuc$ at small $\xiN$.} At $\xiN=0.3$, $\nuc$ is not monotonic in $b$: it has a minimum at intermediate $b$, and for large enough $\gt$ it reaches zero there, which opens an S pocket between two ordered regions (Fig.~S1 of Ref.~\cite{SM}). The pocket opens at $\gt\approx0.45$ to $0.46$ for $\epsilon_t=0$ and at $\gt\approx0.50$ for $\epsilon_t=0.3$ (at $\gt=0.48$, $\nuc$ is still $0.12$ for $\epsilon_t=0.3$).

\textit{Effect of the altermagnetic gradient coupling:}\label{sec:eps}
The gradient coupling $\epsilon_t$ favours N\'eel order without changing the structure of the phase diagram. At $\gt=0.4$ it raises $\xi_c$ by $0.01$ to $0.017$. At $\xiN=0.4$ it lowers the onset field $b_c$ by about $0.04$ ($0.513$ to $0.477$ in the finer onset scan at $\gt=0.40$), and at $\xiN=0.6$ by $0.013$ ($b_c=0.564$ for $\epsilon_t=0$ and $0.550$ for $\epsilon_t=0.3$ at $\gt=0.4$). It also delays the S pocket at $\xiN=0.3$ from $\gt\approx0.45$ to $\approx0.50$ and widens the C region at fixed $\gt$.

The mechanism is the term $\epsilon\,\nu B_{\rm red}$ in $g_x$ and $g_y$. Where $\nu$ and $B_{\rm red}$ are both nonzero, one gradient direction becomes cheaper than the other, which lowers the energy of a state with $\nu\neq0$ of the sign set by the field and shifts the onset. Because this term is linear in $\nu$, the symmetry $\nu\to-\nu$ holds only together with $B\to-B$. At fixed field direction the two signs of $\nu$ are therefore not degenerate, and reversing the field reverses the sign of the selected $\nu$; all results here are for $B>0$, with the branch $\nu>0$ selected.

\begin{figure}[t]
\includegraphics[width=\columnwidth]{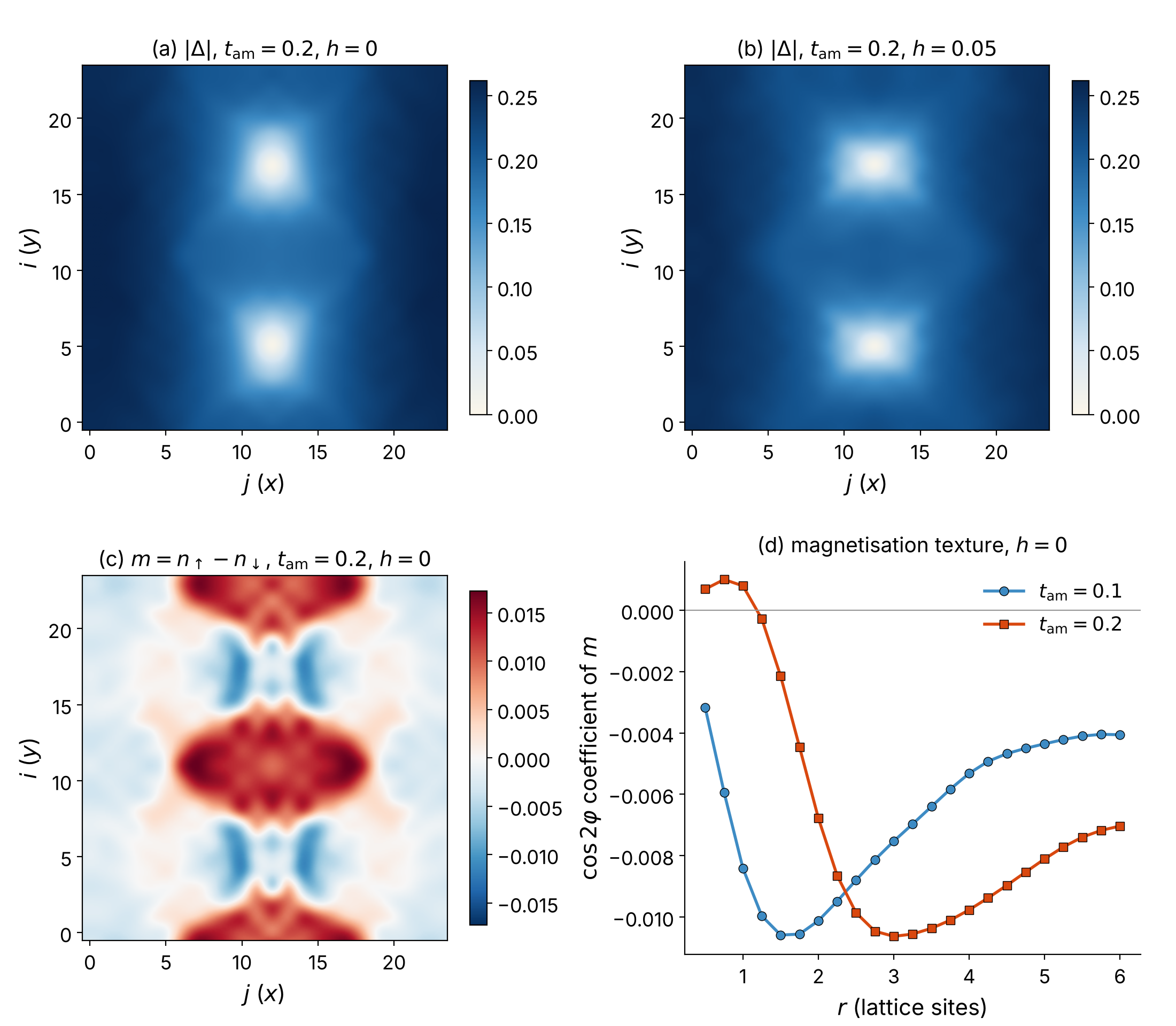}
\caption{BdG on an $L=24$ torus with two vortices. (a,b) $|\Delta|$ at $\tam=0.2$ for $h=0$ and $0.05$. (c) Spin density $m$ at $\tam=0.2$, $h=0$. (d) $\cos2\varphi$ coefficient of $m$ around a vortex at $h=0$ for $\tam=0.1$ and $0.2$. The maps in (a)--(c) are interpolated bicubically between lattice sites.}
\label{fig:bdg}
\end{figure}

\textit{BdG check: vortex magnetisation, shape and arrangement:}
The lattice BdG calculation reproduces the vortex magnetisation expected from the GL structure. At zero Zeeman field the spin density $m=n_\uparrow-n_\downarrow$ around a vortex has a $\cos2\varphi$ texture that changes sign with $\tam$, vanishes at the core and peaks near $\xi$, as expected from Ref.~\cite{Heras} (Fig.~\ref{fig:bdg}). Its far-field amplitude scales roughly linearly with $\tam$: at $r=5$ to $6$ the $\cos2\varphi$ coefficient is $-0.0041$ ($\tam=0.1$) against $-0.0070$ ($\tam=0.2$), a ratio of $0.59$ against $0.5$ for linear scaling; with two values of $\tam$ this is a consistency check, not a fit. The peak position follows the core size, which shrinks at smaller $\tam$: the coefficient peaks at $r\approx1.5$ for $\tam=0.1$ and at $r\approx3$ for $\tam=0.2$, with similar amplitudes of about $-0.011$. The coefficient is obtained by bicubic interpolation of $m$ onto circles of radius $r$ about each core, averaged over the two cores.

A Zeeman field $h$ makes the vortex cores elliptical, and the orientation flips with the sign of $h$. For $\tam=0.2$ the anisotropy appears at $h=\pm0.05$ and $\pm0.07$ but not at $h=\pm0.02$; at $\tam=0$ the cores stay isotropic at $h=0.1$. At $h=0$ the ellipticity measure is set by how the two vortices sit on the lattice ($x/y=0.76$ at $\tam=0.1$ and $0.79$ at $\tam=0.2$, $0.85$ to $0.89$ at $\tam=0$), so it carries no altermagnetic signal. The change of ellipticity from $h=0$ to $h=0.05$ is similar at $\tam=0.1$ and $0.2$, so these cores (about $1.3$ to $2.4$ sites wide) do not resolve a linear dependence on $\tam$.

The polarisation at the core is a Zeeman effect: the monopole of $m$ at $h=0.05$ is $0.028$ ($\tam=0.1$) and $0.019$ ($\tam=0.2$) at $r=2$, so it does not scale with $\tam$.

\textit{Arrangement of the vortex pair:}
Because the altermagnetic hopping is anisotropic, the two vortices of the cell need not sit on the symmetric diagonal. We compare the three layouts above (maps in Fig.~S4 of Ref.~\cite{SM}) for $\tam=0.1,0.15,0.2$ and $h=0.02$ to $0.1$ (Table~\ref{tab:arr}). Each converged state is a self-consistent minimum, but the free energy of a given layout depends on the position of the cores relative to the lattice: two registries of the same layout differ by $0.007$ to $0.016$. This difference is not a convergence error, since tightening the tolerance by two orders of magnitude changes $F$ by only $10^{-11}$. We therefore regard it as lattice-induced metastability and quote an ordering only when the splitting exceeds it.

\begin{table}[t]
\caption{Free energy $\Delta F=F-F_{\rm min}$ of the diagonal (D), $y$-aligned (I) and $x$-aligned (J) layouts, using the lowest registry found. A dash means that the initial condition relaxed into another layout, so no separate minimum exists. $F_{\rm min}$ is the lowest value at that $(\tam,h)$; at $\tam=0.1,h=0.1$ and $\tam=0.15,h=0.05$ the lowest state has tilted core separation $(12,2)$ and $(12,8)$ and lies within $10^{-3}$ of the others.}
\label{tab:arr}
\begin{tabular}{llccc}
\hline\hline
$\tam$ & $h$ & D & I & J \\
\hline
0.1 & 0.02 & 0 & --- & 0.062 \\
0.1 & 0.05 & 0 & 0.031 & 0.080 \\
0.1 & 0.07 & 0 & 0.016 & 0.086 \\
0.1 & 0.10 & 0 & --- & --- \\
0.15 & 0.02 & 0 & 0.024 & 0.049 \\
0.15 & 0.05 & 0.001 & 0.001 & --- \\
0.15 & 0.07 & 0.012 & 0 & --- \\
0.15 & 0.10 & --- & 0 & --- \\
0.2 & 0.02 & 0.001 & 0 & 0.033 \\
0.2 & 0.05 & --- & 0 & --- \\
0.2 & 0.07 & --- & 0 & --- \\
0.2 & 0.10 & --- & 0 & --- \\
\hline\hline
\end{tabular}
\end{table}

Three results stand out. (i) At small $\tam$ the diagonal layout is lowest, by more than the registry scatter at $\tam=0.1$, $h=0.02$ and $0.05$. (ii) At larger $\tam$ and $h$ the I layout is preferred or degenerate with the others; for $\tam=0.2$ with $h\ge0.05$, and for $\tam=0.15$ with $h=0.1$, every initial condition, including the diagonal and J ones, relaxes into it. (iii) The J layout is the highest wherever it exists, and it survives only at low field ($h\le0.07$ at $\tam=0.1$, $h=0.02$ at $0.15$ and $0.2$).

Reversing the sign of $\tam$ exchanges the x and y axes, so $F_{\rm J}(\tam,h)=F_{\rm I}(-\tam,h)$, and reversing both signs is a spin flip, which leaves $F$ unchanged. Hence $F_{\rm J}(\tam,h)=F_{\rm I}(\tam,-h)$: the ordering of the I and J layouts reverses with the sign of the field, as for the ellipticity above (Fig.~S5 of Ref.~\cite{SM}). Near the crossover ($\tam=0.1$ to $0.15$, $h\approx0.05$ to $0.07$) the D, I and tilted layouts are degenerate within the registry scatter, so we do not locate the crossover more precisely.

\textit{Discussion and conclusions:}
Treating the altermagnetic order as a dynamical field changes the vortex problem from one of fixed anisotropy to one of nucleation. The vortex core acts as a trap in which $\nu$ can order before it does in the bulk, and the onset follows mean-field scaling in both $\xiN$ and $b$. The gradient coupling $\epsilon_t$ leaves the structure of the phase diagram unchanged, but it lowers the onset field, delays the S pocket and makes the ordered core elliptical. Because the N\'eel field is dynamical, its sign follows the field and the orientation of the ellipse does not change under field reversal, in contrast to the fixed-$\mathbf N$ case of Ref.~\cite{MB}; in the BdG calculation, where the altermagnetic splitting is fixed, the core shape does flip with the sign of $h$. The BdG calculation supports this picture on the microscopic side within its limits. The vortex magnetisation has the expected $\cos2\varphi$ form, and the preferred arrangement of a vortex pair depends on both $\tam$ and $h$: the diagonal layout is favoured at small $\tam$, the layout aligned with the altermagnetic axis at larger $\tam$ and $h$, and the preferred orientation reverses with the sign of the field. This is the lattice analogue of the field-reversal asymmetry found in Ref.~\cite{MB}, although we compare energies of a vortex pair and do not derive a force law.

Four limits should be stated. First, the GL parameters are free here and have not been mapped onto a microscopic model. Second, the analytic coefficients of Ref.~\cite{Heras} hold in the diffusive limit ($K$ and $\Gamma$ proportional to the scattering time), while our BdG calculation is in the clean limit, so only the structure and the scaling in $\tam$ carry over. Third, the altermagnetic splitting is an input in the BdG calculation, so it tests the vortex magnetisation and arrangement but not the nucleation of a dynamical N\'eel field, which is a GL result. Fourth, the BdG vortex cores are one to two lattice sites wide, so shapes and amplitudes there are lattice-limited, and the arrangement energies are resolved only to the registry scatter of about $0.01$ on a single $L=24$ cell with two vortices.

In conclusion, a superconductor whose altermagnetic order is close to an instability need not show that order in the bulk to display it in a magnetic field: the vortex cores order first, and over a wide range of parameters the N\'eel order is confined to them. The field-reversal behaviour of the cores then distinguishes the two situations. Altermagnetic order nucleated in the cores keeps the orientation of the elliptical core when the field is reversed, while a fixed altermagnetic order rotates it, so measuring the vortex-core shape for both field directions, for example by scanning tunnelling microscopy, would indicate whether the altermagnetism is intrinsic or induced. The next steps are a microscopic calculation in which the altermagnetic order is itself self-consistent, to test the nucleation beyond Ginzburg--Landau theory; estimates of the GL coefficients for candidate materials and superconductor--altermagnet heterostructures; and the field of an isolated vortex and the vortex--vortex interaction, for direct comparison with Ref.~\cite{MB}.

\textit{Acknowledgment:} MK acknowledges the support from Anusandhan National Research Foundation (ANRF), Govt. of India through the grant ANRF/ARG/2025/001620.

\bibliography{references}

\clearpage
\onecolumngrid
\begin{center}
{\large\bfseries Supplemental Material: Altermagnetically ordered vortex cores in superconductors}\\[4pt]
Madhuparna Karmakar\\[2pt]
{\small Department of Physics and Nanotechnology, SRM Institute of Science and Technology, Kattankulathur, Chennai 603203, India}
\end{center}
\vspace{6pt}
\twocolumngrid
\setcounter{equation}{0}\setcounter{figure}{0}\setcounter{table}{0}
\renewcommand{\theequation}{S\arabic{equation}}\renewcommand{\thefigure}{S\arabic{figure}}\renewcommand{\thetable}{S\arabic{table}}

This Supplemental Material gives the iteration equations of the Ginzburg--Landau (GL) solver and their derivation, details of the implementation, and additional GL and Bogoliubov--de Gennes (BdG) results. Equation numbers without the prefix S refer to the main text.

\section{Iteration equations and implementation}
We solve the GL equations with the Fourier relaxation method for periodic vortex lattices introduced in Ref.~\cite{Brandt}, which we extend to include a dynamical N\'eel field. All fields are expanded on the reciprocal lattice of the vortex cell, so a single calculation covers the full range of induction from the dilute lattice up to $H_{c2}$; here $b$ ranges from $0.1$ to $0.65$. London-type approaches, which assume well-separated vortices with rigid cores, do not reach this regime.

The fields are expanded as
\begin{align}
\omega&=\sum_{\mathbf K}a_K\,(1-\cos\mathbf K\!\cdot\!\mathbf r), &
\nu&=\bar\nu+\sum_{\mathbf K}\nu_K\cos\mathbf K\!\cdot\!\mathbf r,\nonumber\\
B&=\bar B+\sum_{\mathbf K}b_K\cos\mathbf K\!\cdot\!\mathbf r, &
\mathbf Q&=\mathbf Q_T+\mathbf Q_L,
\end{align}
with $B_{\rm red}=\sqrt{\ell}\,B$ and $\mathbf Q$ the gauge-invariant gradient. The transverse part is $\mathbf Q_T=c\,\mathbf Q_A-\sum_K b_K(k_y,-k_x)\sin(\mathbf K\!\cdot\!\mathbf r)/K^2$, where $\mathbf Q_A$ is the singular part of the Abrikosov solution that supplies the phase winding at the cores. The longitudinal part is $\mathbf Q_L=\nabla\sum_K p_K\cos(\mathbf K\!\cdot\!\mathbf r)=\nabla\chi$. The start is the Abrikosov solution scaled by $(1-b)$, with $b_K=p_K=\nu_K=0$. Each iteration updates the coefficients in turn (Gauss--Seidel order) through the six equations below. The solver uses cell units: the centred-rectangular cell has sides $(x_1,0)$ and $(x_1/2,y_2)$ with $x_1=1$ and $y_2=(\sqrt3/2)\,y_f$, where $y_f$ is the aspect factor relative to the triangular lattice. In these units, with $\eta=by_2/(8\pi)$, $\ell=b\kappa^2y_2/(2\pi)$, $c=\sqrt\eta$, $g_{x,y}=1\pm\epsilon\nu B_{\rm red}$ and $\langle\cdot\rangle$ the cell average,
\begin{equation}
a_K=\frac{2\langle N_\omega\cos\mathbf K\!\cdot\!\mathbf r\rangle}{1+2\eta(\bar g_xk_x^2+\bar g_yk_y^2)},\label{eq:B}
\end{equation}
\begin{multline}
N_\omega=\omega^2-2\omega+\omega\big(g_xQ_x^2+g_yQ_y^2+\gt\nu^2\big)\\
+\eta\sum_jg_j\frac{(\partial_j\omega)^2}{\omega}-2\eta\sum_j(\partial_jg_j)\,\partial_j\omega\\
-2\eta\sum_j(g_j-\bar g_j)\,\partial_j^2\omega,
\label{eq:Nw}
\end{multline}
\begin{equation}
s=\frac{N_s}{\langle\omega^2\rangle},\quad a_K\to s\,a_K,\label{eq:C}
\end{equation}
\begin{equation}
N_s=\Big\langle\omega-\eta\sum_jg_j\frac{(\partial_j\omega)^2}{\omega}-\omega\sum_jg_jQ_j^2-\gt\nu^2\omega\Big\rangle,
\end{equation}
\begin{multline}
(\ell K^2+\bar\omega)\,b_K=2\langle X\cos\mathbf K\!\cdot\!\mathbf r\rangle-\epsilon\sqrt{\ell}\,K^2\langle\nu\,d\cos\mathbf K\!\cdot\!\mathbf r\rangle\\
+2\epsilon\big[k_x\langle P_y\sin\mathbf K\!\cdot\!\mathbf r\rangle+k_y\langle P_x\sin\mathbf K\!\cdot\!\mathbf r\rangle\big],\label{eq:F}
\end{multline}
\begin{equation}
X=-\omega\bar b+(\bar\omega-\omega)B_r-(\nabla\omega\times\mathbf Q)_z,
\label{eq:X}
\end{equation}
with $d=\mathrm{kin}_x-\mathrm{kin}_y$, $P_j=\nu B_{\rm red}\,\omega\,Q_j$, and $B_r=\sum_Kb_K\cos\mathbf K\!\cdot\!\mathbf r$ the field fluctuation about its mean $\bar b$.
\begin{equation}
\nabla\!\cdot\!\big[\mathbf g\,\omega\,(\mathbf Q_T+\nabla\chi)\big]=0,\quad\mathbf g=(g_x,g_y),\label{eq:G}
\end{equation}
\begin{equation}
\nu_K=\frac{2\langle R\cos\mathbf K\!\cdot\!\mathbf r\rangle}{2\EN\xiN^2\,\ell K^2+c_\nu},\label{eq:D}
\end{equation}
\begin{equation}
\bar\nu=\frac{\langle R\rangle}{c_\nu},\label{eq:E}
\end{equation}
\begin{multline}
R=\nu\big(c_\nu+2\EN-2\EN\nu^2-2\gt\omega\big)\\
-\epsilon B_{\rm red}(\mathrm{kin}_x-\mathrm{kin}_y).
\end{multline}
Equation~\eqref{eq:B} generalises the condensate equation of Ref.~\cite{Brandt} to the $\nu$-dependent coefficients $g_j$, and Eq.~\eqref{eq:C} fixes the overall amplitude through the $K=0$ condition. Equation~\eqref{eq:F} is the curl of the vector equation, which gives the field $b_K$; its two $\epsilon$ terms come from the $\nu B$ coupling (the first from the dependence of $g_{x,y}$ on $B_{\rm red}$ through $\nabla^2(\nu d)$, the second from the coupling to the current $\omega\mathbf Q$). Equations~\eqref{eq:D} and \eqref{eq:E} update the N\'eel field. Their fixed point is the Euler--Lagrange equation of Eq.~(1) of the main text for $\nu$, for any positive constant $c_\nu$, which only sets the relaxation rate; we use $c_\nu=4\EN+2\gt$. Equations~\eqref{eq:B} and \eqref{eq:C} are applied from the first iteration, and Eqs.~\eqref{eq:F}, \eqref{eq:G}, \eqref{eq:D} and \eqref{eq:E} from the seventh.

Three modifications are needed for convergence at large $\epsilon$ and large $b$. First, Eq.~\eqref{eq:G} is solved by preconditioned conjugate gradients rather than by explicit iteration. The explicit update converges only while $\omega$ stays within a factor of about $2$ of its mean, and it fails near $H_{c2}$ for any $\epsilon_t\neq0$. Second, $\mathbf Q_A$ is built from the anisotropic lowest-Landau-level solution, with $K'^2=g_xk_x^2+g_yk_y^2$, so the cores have the correct elliptical winding ($\alpha_x/\alpha_y=g_y/g_x$). The core values $g_A=(g_x,g_y)$ are found self-consistently by an outer loop (relaxation $0.8$, tolerance $2\times10^{-4}$, start $1+\epsilon_t\bar\nu_0b$), and the cell is centred-rectangular with aspect ratio $\sqrt{g_y/g_x}$; the aspect ratio can also be optimised by a parabolic fit of $f$. Third, convergence is declared only when the changes in all of $a_K$, $b_K$, $p_K$, $\nu_K$ and $\bar\nu$ fall below $10^{-13}$.

We monitor three accuracy checks: $s-1$, which vanishes for an exact solution; $\langle B\rangle-b$, which vanishes to round-off; and the core anisotropy $\alpha_x/\alpha_y=g_y/g_x$. Solutions with $\bar\omega\to0$ are classified as normal state. We use $70$ grid points per direction; coarser grids of $32$ and $50$ points fail to converge for $b=0.4$ to $0.9$ even at $\epsilon_t=0$.

\section{Derivation of the iteration equations}
We derive Eqs.~\eqref{eq:B}--\eqref{eq:E} from the free energy, Eq.~(1) of the main text. We use the units of Refs.~\cite{Brandt,Brandt2003}: lengths in units of the penetration depth $\lambda$ and the induction in units of $\sqrt2B_c$, so that $B_{\rm red}=\kappa B/B_{c2}$ is the local induction $B$, $\xiN$ is measured in units of $\lambda$, and
\begin{equation}
\mathrm{kin}_j=\eta\,\frac{(\partial_j\omega)^2}{\omega}+\omega Q_j^2,\qquad \eta=\frac{1}{4\kappa^2},\qquad \nabla\times\mathbf Q=B\hat{\mathbf z}.
\label{eq:kin}
\end{equation}
In these units the coefficient $\ell$ defined above equals $1$. The solver measures lengths in units of the vortex cell; this rescales the gradient terms and replaces $1/(4\kappa^2)$ and $1$ by the values of $\eta$ and $\ell$ given above, with $\eta/\ell=1/(4\kappa^2)$ unchanged. The coupling functions are $g_{x,y}=1\pm\epsilon\nu B$, so that
\begin{equation}
\frac{\partial g_x}{\partial\nu}=-\frac{\partial g_y}{\partial\nu}=\epsilon B,\qquad
\frac{\partial g_x}{\partial B}=-\frac{\partial g_y}{\partial B}=\epsilon\nu .
\label{eq:dg}
\end{equation}
All averages $\langle\cdot\rangle$ are over the cell, and periodicity allows integration by parts without boundary terms. We use $\langle\cos^2\mathbf K\!\cdot\!\mathbf r\rangle=1/2$.

\subsection{Condensate density: Eqs.~\eqref{eq:B} and \eqref{eq:C}}
The couplings $g_j$ depend on $\nu$ and $B$ but not on $\omega$. Varying $f$ with respect to $\omega$ at fixed $\mathbf Q$, $\nu$ and $B$, and using
\begin{equation}
\frac{\delta}{\delta\omega}\Big\langle g_j\eta\frac{(\partial_j\omega)^2}{\omega}\Big\rangle
=-\eta g_j\frac{(\partial_j\omega)^2}{\omega^2}-2\eta\,\partial_j\Big(g_j\frac{\partial_j\omega}{\omega}\Big),
\end{equation}
gives the Euler--Lagrange equation
\begin{multline}
-1+\omega+\sum_jg_jQ_j^2+\gt\nu^2+\eta\sum_jg_j\frac{(\partial_j\omega)^2}{\omega^2}\\
-\frac{2\eta}{\omega}\sum_j(\partial_jg_j)\,\partial_j\omega-\frac{2\eta}{\omega}\sum_jg_j\,\partial_j^2\omega=0 .
\label{eq:elw}
\end{multline}
We multiply by $\omega$ and split $g_j=\bar g_j+(g_j-\bar g_j)$ in the last term, where $\bar g_j$ is the cell average. With $N_\omega$ as defined in Eq.~\eqref{eq:Nw} this gives
\begin{equation}
\Big(1-2\eta\sum_j\bar g_j\partial_j^2\Big)\omega=-N_\omega .
\label{eq:wlin}
\end{equation}
The left-hand side contains the constant-coefficient operator, which is diagonal in the Fourier basis, and all nonlinear and position-dependent terms are on the right. Inserting $\omega=\sum_Ka_K(1-\cos\mathbf K\!\cdot\!\mathbf r)$, the $\cos\mathbf K\!\cdot\!\mathbf r$ component of the left-hand side is $-a_K\big[1+2\eta(\bar g_xk_x^2+\bar g_yk_y^2)\big]$. Projecting both sides onto $\cos\mathbf K\!\cdot\!\mathbf r$ gives Eq.~\eqref{eq:B}. For $\epsilon=0$, $g_j=1$ and $\nu=0$ it reduces to the condensate equation of Ref.~\cite{Brandt}.

Equation~\eqref{eq:B} fixes the shape of $\omega$ but not its overall scale, which is set by the $K=0$ part of Eq.~\eqref{eq:elw}. Multiplying Eq.~\eqref{eq:elw} by $\omega$ and averaging over the cell, the two terms with $\partial_jg_j$ and $g_j\partial_j^2\omega$ cancel after integration by parts, $\langle g_j\partial_j^2\omega\rangle=-\langle(\partial_jg_j)\partial_j\omega\rangle$. What remains is
\begin{equation}
\langle\omega^2\rangle=\Big\langle\omega-\eta\sum_jg_j\frac{(\partial_j\omega)^2}{\omega}-\omega\sum_jg_jQ_j^2-\gt\nu^2\omega\Big\rangle=N_s .
\end{equation}
Under $\omega\to s\omega$ the left-hand side scales as $s^2$ and the right-hand side as $s$, so the rescaling $a_K\to s\,a_K$ with $s=N_s/\langle\omega^2\rangle$ in Eq.~\eqref{eq:C} satisfies this condition, and $s=1$ at the solution.

\subsection{Magnetic field: Eq.~\eqref{eq:F}}
We vary $f$ with respect to the vector potential at fixed $\omega$ and $\nu$, so that $\delta\mathbf Q=-\delta\mathbf A$ and $\delta B=\hat{\mathbf z}\cdot\nabla\times\delta\mathbf Q$. Both $\mathbf Q$ and $B$ enter $f$: through $\omega Q_j^2$ in $\mathrm{kin}_j$, through $B^2$, and through the dependence of $g_j$ on $B$, Eq.~\eqref{eq:dg}. With the supercurrent $J_j=g_j\omega Q_j$ and $d=\mathrm{kin}_x-\mathrm{kin}_y$,
\begin{equation}
\delta f=\big\langle 2\mathbf J\cdot\delta\mathbf Q+H\,\hat{\mathbf z}\cdot\nabla\times\delta\mathbf Q\big\rangle,\qquad H=2B+\epsilon\nu d .
\end{equation}
Integrating the second term by parts, $\langle H\,\hat{\mathbf z}\cdot\nabla\times\delta\mathbf Q\rangle=\langle(\partial_yH,-\partial_xH)\cdot\delta\mathbf Q\rangle$, the stationarity condition is
\begin{equation}
\partial_yH=-2g_x\omega Q_x,\qquad \partial_xH=2g_y\omega Q_y .
\label{eq:amp}
\end{equation}
This is Amp\`ere's law with the anisotropic current and with the field $H$ in place of $2B$. Taking $\partial_x$ of the second and $\partial_y$ of the first equation and subtracting,
\begin{equation}
\nabla^2H=2\big[\partial_x(g_y\omega Q_y)-\partial_y(g_x\omega Q_x)\big].
\end{equation}
We write $g_j=1+(g_j-1)$ with $g_x-1=\epsilon\nu B$ and $g_y-1=-\epsilon\nu B$, and use $\partial_x(\omega Q_y)-\partial_y(\omega Q_x)=(\nabla\omega\times\mathbf Q)_z+\omega B$. With $P_j=\nu B\omega Q_j$ this gives
\begin{equation}
-\nabla^2B+\omega B=-(\nabla\omega\times\mathbf Q)_z+\epsilon(\partial_xP_y+\partial_yP_x)+\frac{\epsilon}{2}\nabla^2(\nu d).
\label{eq:Bfull}
\end{equation}
For $\epsilon=0$ this is the London equation with a variable superfluid density used in Ref.~\cite{Brandt}. To obtain a contraction we write $B=\bar b+B_r$ and $\omega B=\bar\omega B_r+(\omega-\bar\omega)B_r+\omega\bar b$, which leaves the constant-coefficient operator $-\nabla^2+\bar\omega$ on the left:
\begin{equation}
(-\nabla^2+\bar\omega)B_r=X+\epsilon(\partial_xP_y+\partial_yP_x)+\frac{\epsilon}{2}\nabla^2(\nu d),
\end{equation}
with $X$ as defined in Eq.~\eqref{eq:X}. Projecting onto $\cos\mathbf K\!\cdot\!\mathbf r$ and integrating by parts, $\langle\partial_xP_y\cos\mathbf K\!\cdot\!\mathbf r\rangle=k_x\langle P_y\sin\mathbf K\!\cdot\!\mathbf r\rangle$ and $\langle\nabla^2(\nu d)\cos\mathbf K\!\cdot\!\mathbf r\rangle=-K^2\langle\nu d\cos\mathbf K\!\cdot\!\mathbf r\rangle$, gives Eq.~\eqref{eq:F}. In cell units the Laplacian carries the factor $\ell$ and $B$ the factor $\sqrt\ell$, which produces the factors $\ell K^2$ and $\sqrt\ell$ in Eq.~\eqref{eq:F}.

\subsection{Current conservation: Eq.~\eqref{eq:G}}
A variation of the phase, $\delta\mathbf Q=\nabla\delta\chi$, leaves $B$ unchanged. Then $\delta f=\langle2\mathbf J\cdot\nabla\delta\chi\rangle=-2\langle(\nabla\cdot\mathbf J)\,\delta\chi\rangle$, so
\begin{equation}
\nabla\cdot\big[\mathbf g\,\omega\,\mathbf Q\big]=0 ,
\end{equation}
which is Eq.~\eqref{eq:G} with $\mathbf Q=\mathbf Q_T+\nabla\chi$. With the anisotropic current the longitudinal part $\mathbf Q_L=\nabla\chi$ has to be determined explicitly, from the elliptic equation $\nabla\cdot(\mathbf g\,\omega\nabla\chi)=-\nabla\cdot(\mathbf g\,\omega\,\mathbf Q_T)$, which we solve by preconditioned conjugate gradients (an explicit update fails when $\omega$ varies strongly, as noted above).

\subsection{N\'eel field: Eqs.~\eqref{eq:D} and \eqref{eq:E}}
Varying $f$ with respect to $\nu$, and using Eq.~\eqref{eq:dg} for the $\nu$ dependence of $g_j$,
\begin{equation}
-2\EN\xiN^2\nabla^2\nu+2\gt\omega\nu-2\EN\nu+2\EN\nu^3+\epsilon B\,d=0 .
\label{eq:elnu}
\end{equation}
The last term, from the gradient coupling, does not vanish at $\nu=0$. It therefore acts as a source for $\nu$ wherever $B$ and $d$ are both nonzero, and its sign changes with that of $B$. We add $c_\nu\nu$ to both sides with a positive constant $c_\nu$:
\begin{align}
\big(c_\nu-2\EN\xiN^2\nabla^2\big)\nu&=R,\\
R&=\nu\big(c_\nu+2\EN-2\EN\nu^2-2\gt\omega\big)\nonumber\\
&\quad-\epsilon B\,d .
\end{align}
With $\nu=\bar\nu+\sum_K\nu_K\cos\mathbf K\!\cdot\!\mathbf r$, the $\cos\mathbf K\!\cdot\!\mathbf r$ projection gives Eq.~\eqref{eq:D} (with $\ell K^2$ in cell units) and the $K=0$ component gives Eq.~\eqref{eq:E}. At a fixed point the $c_\nu\nu$ terms cancel and Eq.~\eqref{eq:elnu} is recovered for any $c_\nu$; the constant controls only the step size. For stability $c_\nu$ must exceed half the largest local curvature of the right-hand side as a function of $\nu$; the solver reports both quantities at the end of each run so that this can be checked.

\subsection{Symmetry under field reversal}
Equations~\eqref{eq:elw}, \eqref{eq:amp} and \eqref{eq:elnu} are invariant under $(\nu,B,\mathbf Q)\to(-\nu,-B,-\mathbf Q)$ with $\omega$ unchanged, since $g_j$ depends only on the product $\nu B$. A solution at one field direction is therefore mapped onto a solution at the reversed field with $\nu\to-\nu$ and the same $g_j$. In particular, the orientation of the elliptical core is the same for both field directions, while the sign of the N\'eel order follows the field.

\section{Additional GL results}
\subsection{Critical coherence length}
\begin{table}[t]
\caption{Critical coherence length $\xi_c$ at $\gt=0.4$, $\EN=0.15$.}
\label{tab:xic}
\begin{ruledtabular}
\begin{tabular}{ccc}
$b$ & $\xi_c$, $\epsilon_t=0$ & $\xi_c$, $\epsilon_t=0.3$\\
\hline
0.1 & 0.332 & 0.341\\
0.2 & 0.326 & 0.338\\
0.3 & 0.324 & 0.341\\
\end{tabular}
\end{ruledtabular}
\end{table}

Table~\ref{tab:xic} lists the critical coherence length obtained from the fits of $\nuc$ to $(\xi_c-\xiN)^\beta$ described in the main text.

\subsection{Dependence on $\EN$}
For $\epsilon_t=0$ the onset is the linear instability of $\nu=0$ in the ordinary Abrikosov state, whose $\omega$ does not depend on $\gt$ or $\EN$, so $b_c$ depends only on $\gt/\EN$ and $\xiN$. We tested this at $\xiN=0.4$ with $\gt/\EN=8/3$ held fixed. For $\EN=0.05$ the fit through $\nuc=0.170$, $0.256$ and $0.321$ at $b=0.52$, $0.53$ and $0.54$ gives $b_c=0.512$, the same as at $\EN=0.15$ ($0.513$). For $\EN=0.3$, $\nuc$ is zero at $b=0.51$ and $0.275$ at $b=0.52$, so $b_c$ lies between $0.51$ and $0.52$. The amplitude above $b_c$ does depend on $\EN$: $d\nuc^2/db$ is $3.7$ at $\EN=0.05$ and $5.2$ at $0.15$, and at $\EN=0.3$ the solution is the normal state for $b\ge0.53$, because the $\gt\nu^2\omega$ back-action grows with $\gt$.

\subsection{The S pocket}
\begin{figure}[t]
\includegraphics[width=\columnwidth]{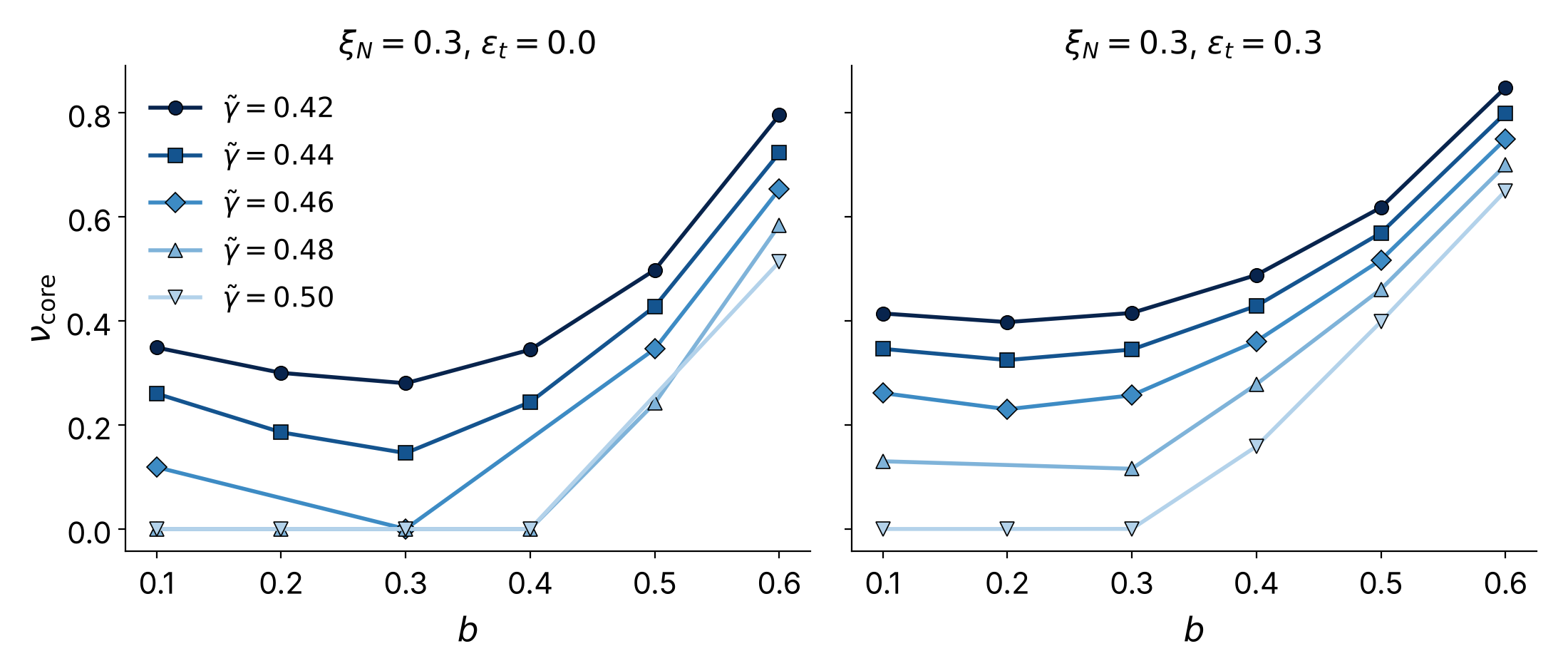}
\caption{$\nuc$ against $b$ at $\xiN=0.3$ for $\gt=0.42$ to $0.50$. Curves that reach $\nuc=0$ at intermediate $b$ define the S pocket. Four scan points that reached the iteration limit are omitted, and the lines join the remaining points.}
\label{fig:pocket}
\end{figure}

At $\xiN=0.3$, $\nuc$ is not monotonic in $b$ (Fig.~\ref{fig:pocket}). For large enough $\gt$ it vanishes at intermediate fields, which opens the S pocket discussed in the main text. The pocket opens at $\gt\approx0.45$ to $0.46$ for $\epsilon_t=0$ and at $\gt\approx0.50$ for $\epsilon_t=0.3$.

\subsection{Core anisotropy and the gradient coupling}
\begin{figure}[t]
\includegraphics[width=\columnwidth]{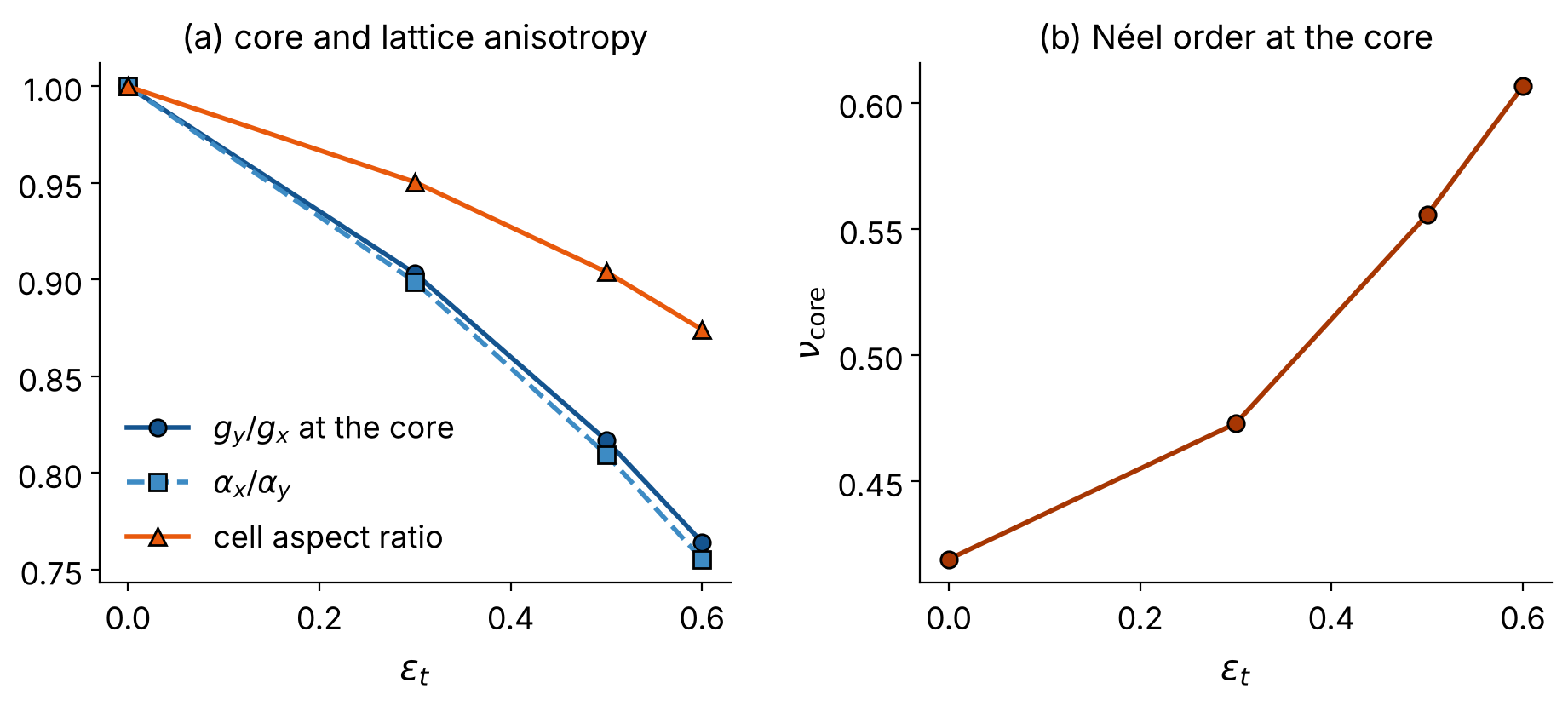}
\caption{(a) Ratio $g_y/g_x$ at the core, ratio $\alpha_x/\alpha_y$ of the core phase winding, and aspect ratio of the vortex cell relative to the triangular lattice, against $\epsilon_t$. (b) N\'eel order $\nuc$ at the core. Parameters as in Fig.~1 of the main text.}
\label{fig:anis}
\end{figure}

\begin{figure*}[t]
\includegraphics[width=0.85\textwidth]{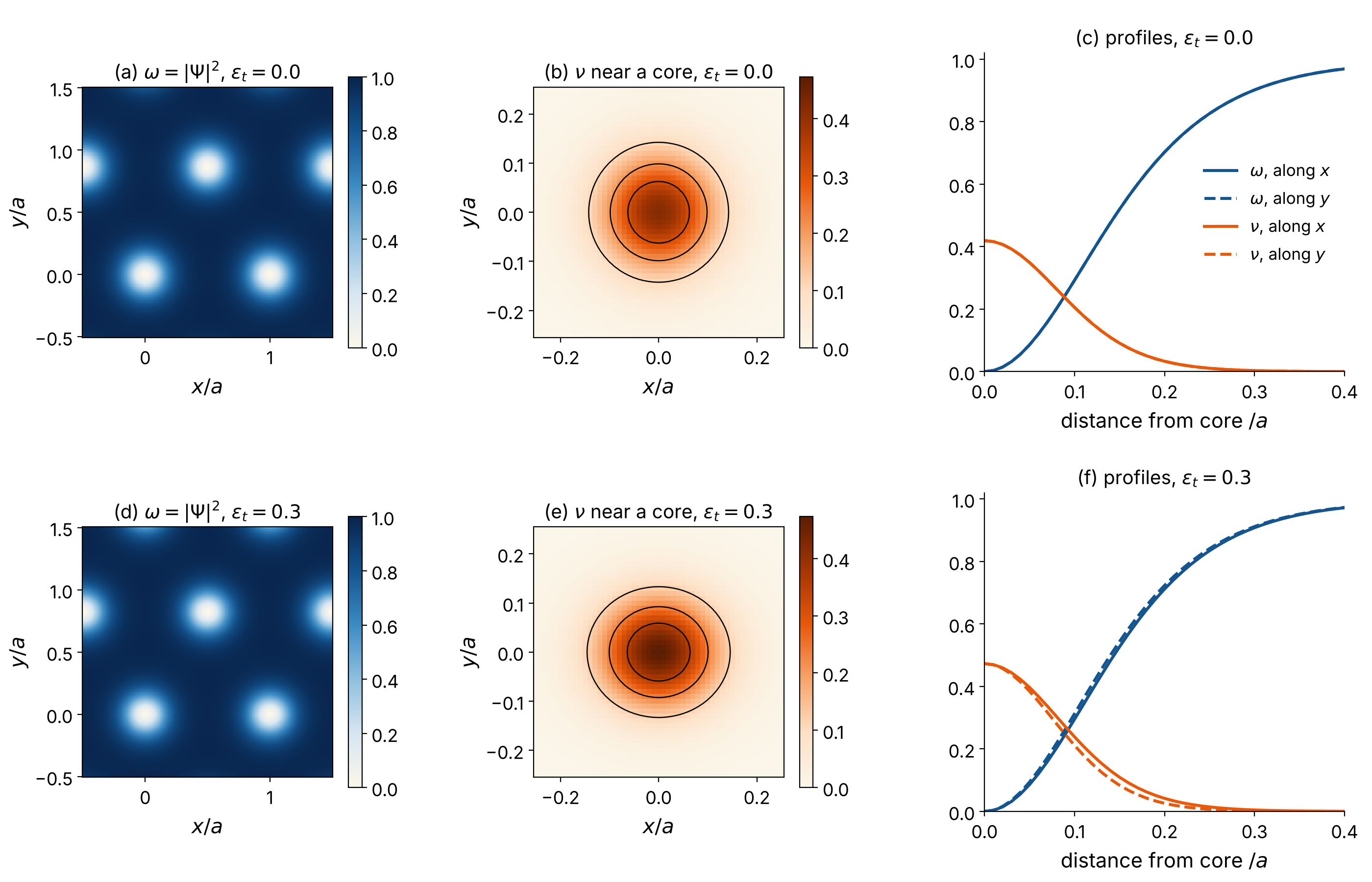}
\caption{As Fig.~1 of the main text, with the bottom row at $\epsilon_t=0.3$ instead of $0.6$.}
\label{fig:core03}
\end{figure*}

Figure~\ref{fig:anis} shows how the anisotropy of the ordered core grows with $\epsilon_t$ at the parameters of Fig.~1 of the main text ($\xiN=0.3$, $\gt=0.4$, $\EN=0.15$, $b=0.1$). The ratio $g_y/g_x$ at the core and the ratio $\alpha_x/\alpha_y$ of the phase winding agree to within about $1\%$ at every $\epsilon_t$, as required by the anisotropic lowest-Landau-level construction. The cell aspect ratio changes about half as fast, because it reflects the cell-averaged anisotropy, which is smaller than at the core. The core value $\nuc$ rises with $\epsilon_t$ from $0.42$ to $0.61$. For $\epsilon_t=1.0$ and $1.5$ the iteration diverges: already in the first outer cycle $g_y$ at the core falls to $0.03$ (for $\epsilon_t=1.0$), outside the range of the linear coupling $g_{x,y}=1\pm\epsilon\nu B$. Figure~\ref{fig:core03} shows the core structure at $\epsilon_t=0.3$, the value used in the phase map, where the distortion is about $10\%$.

\section{Additional BdG results}
\subsection{Vortex-pair layouts}
\begin{figure*}[t]
\includegraphics[width=0.9\textwidth]{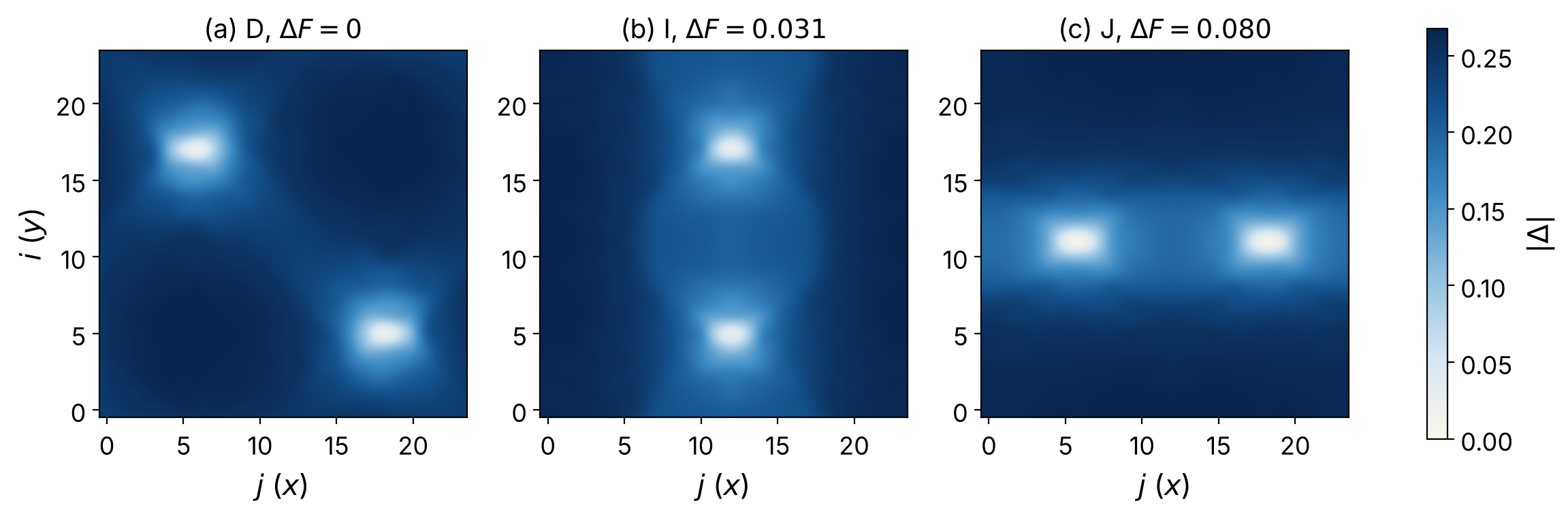}
\caption{$|\Delta|$ on the $L=24$ torus at $\tam=0.1$, $h=0.05$ for the (a) diagonal (D), (b) I and (c) J layouts, with the free energy relative to the lowest layout. The maps are interpolated bicubically between lattice sites.}
\label{fig:layouts}
\end{figure*}

Figure~\ref{fig:layouts} shows the three converged layouts at $\tam=0.1$, $h=0.05$, the point at which the diagonal layout is lowest by more than the registry scatter (Table~I of the main text). Each panel is the self-consistent state reached from the corresponding initial condition. In the I and J layouts (cores aligned along $y$ and $x$, respectively) the region between the two cores has reduced $|\Delta|$ along the line joining them, while in the diagonal layout the cores are as far apart as the cell allows.

\subsection{Field reversal in the BdG calculation}
\begin{figure}[t]
\includegraphics[width=\columnwidth]{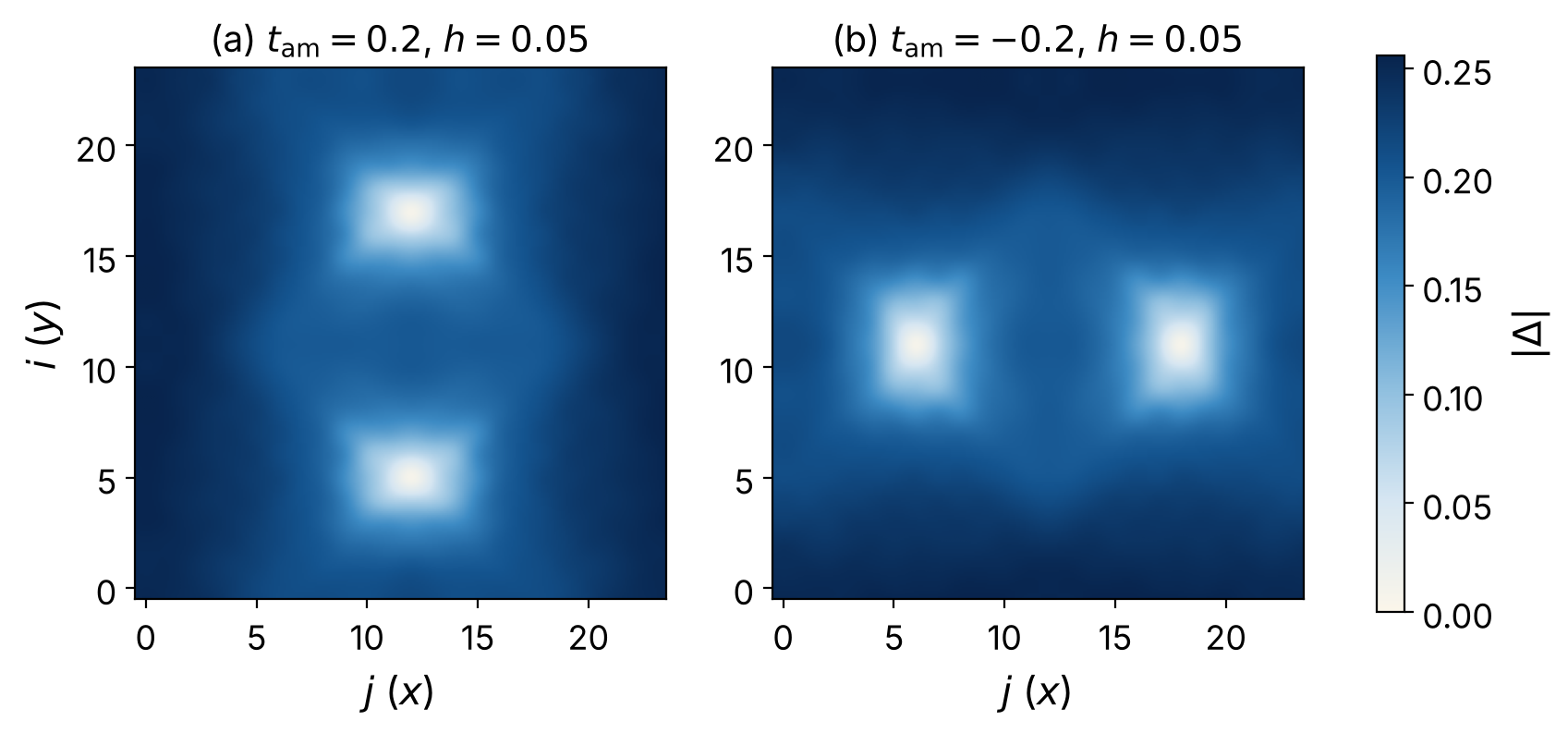}
\caption{$|\Delta|$ at $h=0.05$ for (a) $\tam=0.2$ and (b) $\tam=-0.2$. By spin-flip symmetry (b) is equivalent to $\tam=0.2$ at $h=-0.05$. The maps are interpolated bicubically between lattice sites.}
\label{fig:hflip}
\end{figure}

In the BdG calculation the altermagnetic splitting $\tam$ is fixed. A spin flip maps $(\tam,h)$ onto $(-\tam,-h)$, so the state at $(-\tam,h)$ is equivalent to the state at $(\tam,-h)$. Figure~\ref{fig:hflip} compares $\tam=0.2$ and $\tam=-0.2$ at $h=0.05$. Both the shape of the cores and the orientation of the vortex pair rotate by $90^\circ$, so for a fixed altermagnetic order the vortex structure changes under field reversal. This differs from the GL result with a dynamical N\'eel field, where the sign of $\nu$ follows the field and the core shape is unchanged (see the last part of the derivation above).

\end{document}